\documentclass[aps,pra,twocolumn,superscriptaddress,amsmath,amssymb,longbibliography]{revtex4-2}

\usepackage{graphicx}
\usepackage{bm}
\usepackage{amsthm}
\usepackage[colorlinks=true,linkcolor=blue,citecolor=blue,urlcolor=blue]{hyperref}

\newtheorem{theorem}{Theorem}
\newtheorem{corollary}{Corollary}
\newtheorem{proposition}{Proposition}
\theoremstyle{remark}

\newcommand{\E}{\mathbb{E}}
\newcommand{\Pfa}{P_{\mathrm{FA}}}
\newcommand{\Pmiss}{P_{\mathrm{miss}}}
\newcommand{\dd}{\mathrm{d}}

\begin{document}

\title{Exact optimal single-shot discrimination of a relaxing qubit under continuous measurement}

\author{Sinan Bugu}
\affiliation{Department of Physics and Astronomy, North Carolina State University, Raleigh, North Carolina 27695, USA}
\affiliation{BuQuLab LLC, Winston-Salem, North Carolina, USA}
 \email{sbugu@ncsu.edu} 

\date{\today}

\begin{abstract}
Energy relaxation sets an exact floor on the equal-prior assignment error of a qubit monitored by an instantaneous Gaussian detector. For irreversible decay with lifetime $T_1$ and Kullback--Leibler information rate $J$, the floor is
$P_e^\star(\infty)=\tfrac12[1-\Lambda^{-1/\Lambda}e^{-1/\Lambda}/\Gamma(1+1/\Lambda)]$,
where $\Lambda=JT_1$. At acquisition time $T$ the excess error is at most $2Q_{\mathcal N}(\sqrt{JT/2})$, where $Q_{\mathcal N}$ is the Gaussian tail. This gives a sufficient acquisition time for any error target above the floor. The infinite-window likelihood-ratio law also gives the optimal receiver operating characteristic, unequal-prior Bayes risk, and a strong-measurement expansion with an explicit remainder bound. In a representative dispersive-readout benchmark at matched $J$ and $T_1$, the first tested windows that clear $5\%$ assignment error by two Monte Carlo standard errors are $0.715\,\mu$s for instantaneous response and $1.370\,\mu$s for a cavity with $\kappa/(2\pi)=1.4$ MHz (5 ns acquisition-time scan). In the simulations the cavity also raises the late-time error. Over the tested range of $\kappa/J$ and $JT_1$, the excess over the instantaneous floor is about $3$--$4$ times $\Gamma/(2\kappa)$. A continuous-record truncation bound limits what a longer acquisition could remove to a small fraction of this excess.
\end{abstract}

\maketitle

\section{Introduction}
\label{sec:intro}

Two quantities set the readout design problem: the lowest assignment error permitted by relaxation, and the acquisition time sufficient to approach that error. Readout contributes to both the error and the cycle time of error-corrected superconducting memories~\cite{Google2025}, and recent work has shortened dispersive readout through Purcell-filter design~\cite{Sunada2024,Spring2025} and dynamic control of the dispersive shift~\cite{Swiadek2024}. An excited qubit may relax before the record identifies its initial state~\cite{Gambetta2007,Walter2017,Krantz2019,Chen2023}. For a white Gaussian detector with instantaneous response and irreversible exponential decay, we give the exact error floor and a finite-window guarantee. We then quantify how a finite cavity response changes the acquisition-time decision and the late-time error at matched steady-state $J$ and $T_1$.

Gambetta \emph{et al.}~\cite{Gambetta2007} derived the optimal nonlinear filter for this model and characterized its performance by Monte Carlo. Ng and Tsang~\cite{NgTsang2014} formulated optimal processing with spontaneous transitions in the estimator--correlator framework~\cite{Kailath1969,Tsang2012}. D'Anjou and Coish~\cite{DAnjou2014} treated a pulse model that contains this record as the limit of a deterministic turn-on time. They obtained the boxcar error asymptotically and the maximum-likelihood error by Monte Carlo. Related work treats adaptive decisions in state readout~\cite{DAnjou2016} and hidden-Markov methods for qubit readout~\cite{Martinez2020}. Trained linear filters extend matched filtering to records with correlated noise and to more than two states~\cite{Khan2024}. We use Dufresne's identity~\cite{Dufresne1990,Yor1992,MatsumotoYor2005} to identify the infinite-window likelihood-ratio law and evaluate the error, receiver operating characteristic, and unequal-prior risk in closed form. Finite-window error is bounded analytically for the instantaneous model and evaluated numerically in the cavity comparison.

Dufresne's identity and the inverse-gamma laws of related change-point statistics~\cite{Shiryaev1963,PollakSiegmund1985,FeinbergShiryaev2006} are classical. With $X_t=\mu_et-y_t$, the drift of $X$ is zero before a jump and $d$ after it. The record is then the observation process of the Wiener disorder problem with a prior atom at zero~\cite{GapeevPeskir2006}, with $H_0$ the disorder at time zero and $H_1$ the disorder at an exponential time. For equal prior weights of these two components, the likelihood ratio of the full record is the ratio of their posterior weights; for unequal weights the two differ by the prior-odds factor. The posterior weights have the exponential-functional form of the posterior-odds representation in Ref.~\cite[Eq.~(2.6)]{GapeevPeskir2006}. Once the law of this ratio is known, the Bayes error is obtained from a limited expectation of an inverse-gamma variable, a standard truncated-loss calculation~\cite{Klugman2012}, and the ROC and prior dependence are those of a test between two gamma laws. The leading $\epsilon\log\epsilon^{-1}$ scaling of minimal filtering errors for slowly switching Markov chains, with the Kullback--Leibler divergence in the denominator, is also known~\cite{KhasminskiiZeitouni1996,Golubev2000}. We have not, however, found the exact optimal error of the relaxation-limited readout problem, its ROC, or its finite-window behavior stated in the literature.

Section~\ref{sec:model} defines the model and conventions, and Sec.~\ref{sec:lr} gives the exact finite-time likelihood ratio. The main theorem is proved in Sec.~\ref{sec:main}. Sections~\ref{sec:roc}--\ref{sec:finite} derive the ROC, the prior dependence, the asymptotics, and the finite-window bounds, and Sec.~\ref{sec:numerics} reports independent numerical checks. Section~\ref{sec:cavity} compares instantaneous and finite cavity response. We compare with Refs.~\cite{Gambetta2007,NgTsang2014} in Sec.~\ref{sec:comparison} and discuss uses and limitations in Sec.~\ref{sec:discussion}. The appendices contain a second derivation, the proofs of the bounds, and numerical and reproducibility details.

\section{Model and conventions}
\label{sec:model}

We consider two hypotheses about the state prepared before the measurement starts at $t=0$.
\begin{itemize}
\item[(A1)] $H_1$: the qubit is in the excited state $e$; $H_0$: it is in the ground state $g$. The prior probabilities are $\pi_1$ and $\pi_0$, equal ($\pi_0=\pi_1=\tfrac12$) unless stated otherwise.
\item[(A2)] Under $H_1$ the qubit jumps irreversibly from $e$ to $g$ at a random time $\tau\sim\mathrm{Exp}(\Gamma)$, $\Gamma=1/T_1$, independent of the measurement noise. There are no other transitions: no thermal excitation, no return to $e$, and no measurement-induced transitions. Under $H_0$ the qubit remains in $g$.
\item[(A3)] The measurement record is
\begin{equation}
\dd y_t=\mu_{s(t)}\,\dd t+\dd W_t ,
\label{eq:record}
\end{equation}
where $s(t)\in\{e,g\}$ is the instantaneous state, $\mu_e\neq\mu_g$ are known constants, and $W$ is a standard Wiener process. The noise intensity has been normalized to one. The detector response is instantaneous, so cavity ring-up and finite amplifier bandwidth are excluded.
\item[(A4)] The decision uses the full record $\{y_t\}_{0\le t\le T}$ and minimizes the error probability (Bayes decision).
\end{itemize}

Let $d=\mu_e-\mu_g$. The Kullback--Leibler divergence rate between the record laws with the qubit held in $e$ and in $g$ is
\begin{equation}
J=\frac{d^2}{2},\qquad \Lambda=J\,T_1=\frac{J}{\Gamma}.
\label{eq:Lambda}
\end{equation}
The single dimensionless parameter $\Lambda$ is the information accumulated per relaxation time, measured in nats. We denote by $P_e^\star(T)$ the Bayes error for a window $T$, by $P_e^\star(\infty)$ its limit for $T\to\infty$, and by $F^\star=1-2P_e^\star$ the corresponding visibility for equal priors, termed fidelity by Gambetta \emph{et al.}.

\emph{Conventions.} The mapping of $\Lambda$ to device parameters depends on how the measurement strength is defined. In the notation of Ref.~\cite{Gambetta2007}, $\psi\,\dd\tau=i(\tau)\,\dd\tau+\mathrm{SNR}^{-1/2}\dd W$ with $\tau=t/T_1$, $i=\pm1$, and the signal-to-noise ratio $\mathrm{SNR}$ quoted after time $T_1$. This gives
\begin{equation}
\Lambda=2\,\mathrm{SNR}_{T_1}.
\label{eq:gambetta_map}
\end{equation}
For a record normalized to the qubit observable, $\dd I=\sigma_z\,\dd t+(4\eta\Gamma_m)^{-1/2}\dd W$ with efficiency $\eta$ and measurement rate $\Gamma_m$ so defined, one has $J=8\eta\Gamma_m$ and $\Lambda=8\eta\Gamma_mT_1$. For the standard diffusive stochastic master equation with Lindblad operator $\sqrt{\Gamma_\varphi/2}\,\sigma_z$, measurement-induced dephasing rate $\Gamma_\varphi$, and detection efficiency $\eta$~\cite{WisemanMilburn2009}, the record is $\dd y=\sqrt{2\eta\Gamma_\varphi}\langle\sigma_z\rangle\dd t+\dd W$, so $J=4\eta\Gamma_\varphi$ and the two conventions are related by $\Gamma_m=\Gamma_\varphi/2$. Because measurement rates are defined differently across the literature~\cite{Clerk2010,Gambetta2008}, all results below are stated in terms of $J$ and $\Lambda$, which avoids this ambiguity.

\section{Exact likelihood ratio}
\label{sec:lr}

Let $P_0$ and $P_1$ denote the laws of the record under $H_0$ and $H_1$. Under $P_0$, $\tilde W_t:=y_t-\mu_g t$ is a standard Wiener process. Define
\begin{equation}
M_t=\exp\!\left(d\,\tilde W_t-\tfrac12 d^2 t\right).
\label{eq:M}
\end{equation}
Conditional on the decay time $\tau=s$, Girsanov's theorem~\cite{LiptserShiryaev2001} gives the density of the record law on $\mathcal F_T=\sigma(y_t:t\le T)$ with respect to $P_0$ as $M_{s\wedge T}$. Because $\tau$ is independent of the noise, averaging over $\tau$ (Fubini) gives the exact likelihood ratio
\begin{equation}
L_T=\frac{\dd P_1}{\dd P_0}\Big|_{\mathcal F_T}=e^{-\Gamma T}M_T+\Gamma\!\int_0^T\!e^{-\Gamma s}M_s\,\dd s .
\label{eq:LT}
\end{equation}
Equation~\eqref{eq:LT} holds at every finite $T$. It is a nonnegative $P_0$-martingale with $\E_0L_T=1$, and It\^o's formula gives $\dd L_T=e^{-\Gamma T}M_T\,d\,\dd\tilde W_T$. This mixture over decay times is what the nonlinear filters of Refs.~\cite{Gambetta2007,NgTsang2014} evaluate recursively, and Ng and Tsang give the decay-only estimator in closed form [Eqs.~(3.31)--(3.32) of Ref.~\cite{NgTsang2014}]; the Wonham filter~\cite{Wonham1964} gives the equivalent forward recursion, which for a qubit is the Bayesian update of the level populations from the continuous record~\cite{Korotkov1999}.

The minimum error probability with priors $\pi_0,\pi_1$ is
\begin{equation}
P_e^\star(T)=\E_0\!\left[\min\left(\pi_0,\pi_1L_T\right)\right],
\label{eq:bayes}
\end{equation}
which for equal priors reads $P_e^\star(T)=\tfrac12\E_0\min(1,L_T)$. The optimal rule decides $H_1$ when $\pi_1 L_T>\pi_0$.

\section{Main result}
\label{sec:main}

We write $P(a,u)=\gamma(a,u)/\Gamma(a)$ and $Q(a,u)=\Gamma(a,u)/\Gamma(a)$ for the regularized lower and upper incomplete gamma functions~\cite{Abramowitz1964}, and $x=1/\Lambda$.

\begin{theorem}[Exact infinite-window error]
\label{thm:main}
Under assumptions (A1)--(A4) with equal priors:
\begin{enumerate}
\item $L_T\to L_\infty:=\Gamma\int_0^\infty e^{-\Gamma s}M_s\,\dd s$ almost surely under $P_0$. Moreover $\E_0L_\infty=1$, so $P_1$ and $P_0$ are equivalent on $\mathcal F_\infty$ and $\dd P_1/\dd P_0|_{\mathcal F_\infty}=L_\infty$.
\item Under $P_0$,
\begin{equation}
L_\infty\overset{d}{=}\frac{1}{\Lambda Z},\qquad Z\sim\mathrm{Gamma}(1+1/\Lambda,\,1),
\label{eq:law}
\end{equation}
where $\mathrm{Gamma}(a,1)$ has density $z^{a-1}e^{-z}/\Gamma(a)$.
\item The false-alarm and miss probabilities of the optimal rule are
\begin{equation}
\Pfa=P(1+x,x),\qquad \Pmiss=Q(x,x),
\label{eq:components}
\end{equation}
and the optimal error and visibility are
\begin{equation}
P_e^\star(\infty)=\frac12\left[1-\frac{\Lambda^{-1/\Lambda}e^{-1/\Lambda}}{\Gamma(1+1/\Lambda)}\right],\qquad
F^\star=\frac{x^xe^{-x}}{\Gamma(1+x)}.
\label{eq:main}
\end{equation}
\end{enumerate}
\end{theorem}

\begin{proof}
(i) Under $P_0$, $\ln M_t=d\tilde W_t-d^2t/2\to-\infty$ almost surely, at a linear rate. Hence $e^{-\Gamma T}M_T\to0$ and the integral in Eq.~\eqref{eq:LT} converges almost surely. By Tonelli, $\E_0L_\infty=\Gamma\int_0^\infty e^{-\Gamma s}\E_0M_s\,\dd s=1$. A nonnegative martingale with $\E_0 L_\infty=\E_0 L_0$ is uniformly integrable, so $L_\infty$ is the density of $P_1$ on $\mathcal F_\infty$. Since $L_\infty>0$ almost surely, the two laws are equivalent. Bounded convergence in Eq.~\eqref{eq:bayes} gives $P_e^\star(\infty)=\tfrac12\E_0\min(1,L_\infty)$, which is the Bayes error of the full infinite record.

(ii) Change time to $v=d^2s$ and set $W_v=d\,\tilde W_{v/d^2}$, a standard Wiener process. Since $\Gamma/d^2=1/(2\Lambda)$,
\begin{equation}
L_\infty=\frac{1}{2\Lambda}\int_0^\infty\exp\!\left[W_v-\left(\tfrac12+\tfrac{1}{2\Lambda}\right)v\right]\dd v .
\label{eq:timechange}
\end{equation}
Dufresne's identity~\cite{Dufresne1990,MatsumotoYor2005} states that for a standard Brownian motion $\beta$ and $\nu>0$,
\begin{equation}
\int_0^\infty e^{2(\beta_t-\nu t)}\,\dd t\overset{d}{=}\frac{1}{2Z_\nu},\qquad Z_\nu\sim\mathrm{Gamma}(\nu,1).
\label{eq:dufresne}
\end{equation}
Writing $W_v=2\beta_{v/4}$ and $v=4t$, the integral in Eq.~\eqref{eq:timechange} equals $4\int_0^\infty e^{2(\beta_t-\nu t)}\dd t$ with $\nu=1+1/\Lambda$, i.e., $2/Z_\nu$ in law. This proves Eq.~\eqref{eq:law}. Appendix~\ref{app:second} gives an independent derivation of Eq.~\eqref{eq:law} that does not use Eq.~\eqref{eq:dufresne}.

(iii) The optimal rule decides $H_1$ iff $L_\infty>1$, i.e., iff $Z<x$. Thus $\Pfa=P_0(Z<x)=P(1+x,x)$. The miss probability is $P_1(L_\infty\le1)=\E_0[L_\infty;L_\infty\le1]=\Lambda^{-1}\E[Z^{-1};Z\ge x]=\Gamma(x,x)/[\Lambda\,\Gamma(1+x)]=Q(x,x)$, using $\Lambda\Gamma(1+x)=\Gamma(x)$. Finally, the recurrence $P(x+1,u)=P(x,u)-u^xe^{-u}/\Gamma(x+1)$ gives $\Pfa+\Pmiss=1-x^xe^{-x}/\Gamma(1+x)$, which yields Eq.~\eqref{eq:main}.
\end{proof}

\emph{Gamma-pair form.} Since $\dd P_1/\dd P_0=L_\infty=1/(\Lambda Z)$ and $\Lambda\Gamma(1+x)=\Gamma(x)$, tilting the $H_0$ density of $Z$ gives
\begin{equation}
Z\mid H_0\sim\mathrm{Gamma}(1+x,1),\qquad Z\mid H_1\sim\mathrm{Gamma}(x,1).
\label{eq:gammapair}
\end{equation}
For this discrimination problem the full record is therefore equivalent to a single observation of $Z$, and readout becomes a test between two gamma laws. Because their densities cross only at $z=x$, $F^\star=P(x,x)-P(1+x,x)$ is their total-variation distance, and Corollaries~\ref{cor:roc} and~\ref{cor:priors} below are simply the standard ROC and Bayes risk of this pair.

\begin{figure}[t]
\includegraphics[width=\columnwidth]{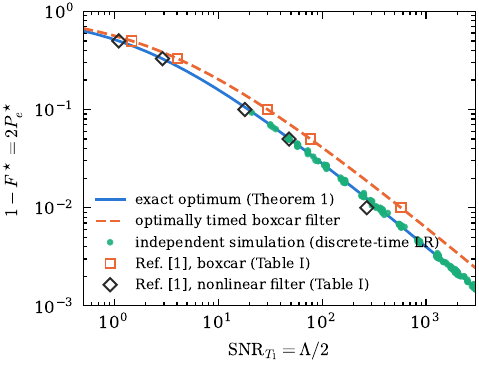}
\caption{Visibility deficit $1-F^\star=2P_e^\star(\infty)$ of Theorem~\ref{thm:main} versus $\mathrm{SNR}_{T_1}=\Lambda/2$ (solid). Dashed: optimally timed boxcar filter with optimal threshold, computed semi-analytically for the same model. Dots: independent discrete-time likelihood-ratio simulations in the regime where the finite-window correction is below 1\% (Sec.~\ref{sec:numerics}). Open symbols: Table~I of Ref.~\cite{Gambetta2007}, boxcar (squares) and nonlinear filter (diamonds), plotted at the reported SNR and target fidelity.}
\label{fig:fidelity}
\end{figure}

For $\Lambda\to0$, Stirling's formula gives $F^\star=\sqrt{\Lambda/2\pi}\,[1+O(\Lambda)]$ and $P_e^\star\to\tfrac12$, while for $\Lambda\to\infty$, $P_e^\star\to0$ as described in Sec.~\ref{sec:asym}. Misses dominate the error: $\Pfa=\Lambda^{-1}-(\ln\Lambda+\tfrac32-\gamma)\Lambda^{-2}+O(\ln^2\Lambda/\Lambda^3)$, whereas $\Pmiss=(\ln\Lambda-\gamma)/\Lambda+O(\ln^2\Lambda/\Lambda^2)$, where $\gamma$ is the Euler--Mascheroni constant [Fig.~\ref{fig:roc}(a)]. Figure~\ref{fig:fidelity} shows $1-F^\star$ as a function of $\mathrm{SNR}_{T_1}=\Lambda/2$.

\section{ROC and unequal priors}
\label{sec:roc}

The law~\eqref{eq:law} determines the full trade-off between the two error types.

\begin{corollary}[Exact ROC]
\label{cor:roc}
For the likelihood-ratio test that decides $H_1$ iff $L_\infty>t$, with $u=1/(\Lambda t)\in(0,\infty)$,
\begin{equation}
\Pfa(u)=P(1+x,u),\qquad \Pmiss(u)=Q(x,u).
\label{eq:roc}
\end{equation}
By the Neyman--Pearson lemma, Eq.~\eqref{eq:roc} is the optimal ROC of the infinite-window problem. As $\Lambda\to\infty$ at fixed false-alarm level,
\begin{equation}
\Lambda\,\Pmiss\to E_1\!\left(-\ln(1-\Pfa)\right),
\label{eq:roc_limit}
\end{equation}
where $E_1$ is the exponential integral. For small false-alarm level $\alpha$, $\Pmiss\simeq[\ln(1/\alpha)-\gamma]/\Lambda$.
\end{corollary}

\begin{proof}
The first part follows exactly as in Theorem~\ref{thm:main}(iii) with threshold $t$. For the limit, $Q(x,u)=\Gamma(x,u)/\Gamma(x)$ with $\Gamma(x,u)\to E_1(u)$ and $\Gamma(x)\sim 1/x$ as $x\to0$, while $P(1+x,u)\to1-e^{-u}$.
\end{proof}

\begin{corollary}[Unequal priors]
\label{cor:priors}
With priors $\pi_0,\pi_1$ and $c=\pi_1/(\pi_0\Lambda)$,
\begin{equation}
P_e^\star(\infty)=\pi_0\,P(1+x,c)+\pi_1\,Q(x,c).
\label{eq:priors}
\end{equation}
\end{corollary}

\begin{figure*}[t]
\includegraphics[width=\textwidth]{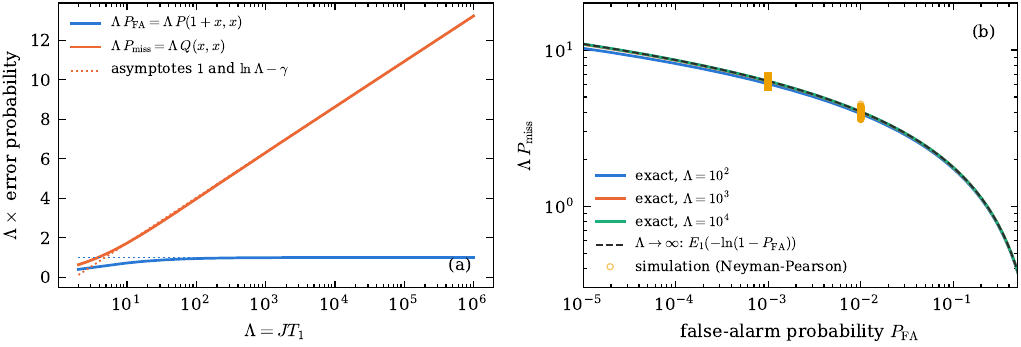}
\caption{(a) Error components of the optimal test, Eq.~\eqref{eq:components}, scaled by $\Lambda$, with their asymptotes. Misses dominate for $\Lambda\gg1$. (b) Exact ROC, Eq.~\eqref{eq:roc}, in the scaled form $\Lambda\Pmiss$ versus $\Pfa$ for $\Lambda=10^2,10^3,10^4$, together with the limit~\eqref{eq:roc_limit} (dashed). Symbols: Neyman--Pearson miss rates at $\Pfa=10^{-2}$ and $10^{-3}$ from the independent simulations (265 configurations each) in the regime where the finite-window correction is negligible.}
\label{fig:roc}
\end{figure*}

This follows from Eq.~\eqref{eq:bayes} and Eq.~\eqref{eq:law} with threshold $\pi_0/\pi_1$. Figure~\ref{fig:roc}(b) shows that the scaled ROC $\Lambda\Pmiss$ versus $\Pfa$ collapses onto the limit~\eqref{eq:roc_limit} already for $\Lambda\gtrsim10^2$, and that the Neyman--Pearson miss rates of the independent simulations agree with Eq.~\eqref{eq:roc}.

\section{Strong-measurement asymptotics}
\label{sec:asym}

Let $\ell=\ln\Lambda+1-\gamma$.

\begin{proposition}[Expansion and explicit bounds]
\label{prop:asym}
As $\Lambda\to\infty$,
\begin{equation}
P_e^\star(\infty)=\frac{\ell}{2\Lambda}-\frac{\ell^2-\pi^2/6}{4\Lambda^2}+O\!\left(\frac{\ln^3\Lambda}{\Lambda^3}\right).
\label{eq:expansion}
\end{equation}
Moreover, for every $\Lambda\ge1$,
\begin{equation}
-\frac{\left(\ell+\pi^2/(12\Lambda)\right)^2}{4\Lambda^2}\le P_e^\star(\infty)-\frac{\ell}{2\Lambda}\le\frac{\pi^2}{24\Lambda^2}.
\label{eq:bounds}
\end{equation}
\end{proposition}

\begin{figure}[t]
\includegraphics[width=\columnwidth]{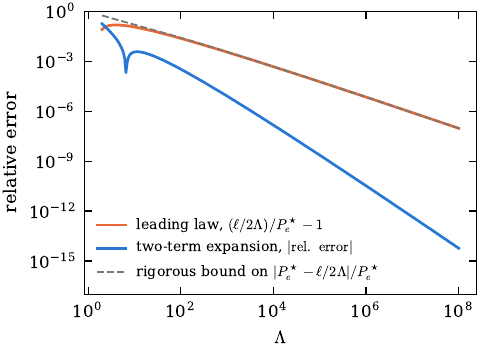}
\caption{Relative accuracy of the leading law $\ell/(2\Lambda)$ and of the two-term expansion~\eqref{eq:expansion}, computed against Eq.~\eqref{eq:main} in 50-digit arithmetic. Dashed: rigorous bound on $|P_e^\star-\ell/(2\Lambda)|/P_e^\star$ from Eq.~\eqref{eq:bounds}.}
\label{fig:asym}
\end{figure}

Appendix~\ref{app:bounds} gives the proof, which uses the series of $\ln\Gamma(1+x)$ and elementary bounds on $1-e^{u}$. By Eq.~\eqref{eq:bounds}, the leading term $\ell/(2\Lambda)$ is an upper bound up to $\pi^2/(24\Lambda^2)$; numerically, it overestimates the exact error by $0.36\%$ at $\Lambda=10^3$ and by $0.047\%$ at $\Lambda=10^4$ (Fig.~\ref{fig:asym}). The two-term form~\eqref{eq:expansion} is accurate to better than $10^{-3}$ relative error for $\Lambda\gtrsim50$. At leading order, the scaling $\ln\Lambda/\Lambda$ with the information rate in the denominator has the same structure as the classical asymptotics for filtering slowly switching chains~\cite{KhasminskiiZeitouni1996,Golubev2000}. Those results concern the filtering error of the current state rather than a terminal test of the initial state, and they do not give the constant $1-\gamma$ or the bounded remainder.

\emph{Effective decision time.} Write the leading term as
\begin{equation}
P_e^\star(\infty)\simeq\tfrac12\,\Gamma\,T_{\mathrm{eff}},\qquad T_{\mathrm{eff}}=\frac{\ln\Lambda+1-\gamma}{J}.
\label{eq:Teff}
\end{equation}
To leading order, then, the optimal error is the prior weight $\tfrac12$ of the excited state times the probability that an excited qubit decays within an effective decision time $T_{\mathrm{eff}}$, the time needed to accumulate about $\ln\Lambda$ nats, which grows only logarithmically with $\Lambda$. $T_{\mathrm{eff}}$ describes the leading-order relaxation error, while the optimal test uses the full record and has no fixed cutoff. Within the ideal model, Eq.~\eqref{eq:Teff} supplies a value for the cutoff time $T_0$ in heuristic readout error budgets that assign the excited state a relaxation error of the form $\int_0^{T_0}\Gamma\,\dd t$~\cite{Bengtsson2024}; the average over both prepared states is half of this. For example, $J=218\,\mu\mathrm{s}^{-1}$ and $T_1=86\,\mu\mathrm{s}$ give $\Lambda=1.87\times10^4$, $P_e^\star(\infty)=2.736\times10^{-4}$, and $T_{\mathrm{eff}}=47.1$ ns.

\section{Finite observation windows}
\label{sec:finite}

We do not have a closed form for $P_e^\star(T)$ at finite $T$, but the infinite-window result bounds it rigorously from both sides.

\begin{theorem}[Finite-window sandwich]
\label{thm:finite}
Under (A1)--(A4) with equal priors, for every $T>0$,
\begin{equation}
P_e^\star(\infty)\le P_e^\star(T)\le P_e^\star(\infty)+2\,Q_{\mathcal N}\!\left(\sqrt{JT/2}\right),
\label{eq:sandwich}
\end{equation}
where $Q_{\mathcal N}(z)=\int_z^\infty e^{-s^2/2}\dd s/\sqrt{2\pi}$ is the Gaussian tail function.
\end{theorem}

\begin{proof}
The lower bound holds because the Bayes risk, $P_e^\star=\tfrac12(1-\|P_0-P_1\|_{\mathrm{TV}})$ for equal priors, cannot increase when the observed $\sigma$-algebra is enlarged from $\mathcal F_T$ to $\mathcal F_\infty$.

For the upper bound, write $L_T-L_\infty=e^{-\Gamma T}M_T(1-L')$ with $L'=\Gamma\int_0^\infty e^{-\Gamma u}(M_{T+u}/M_T)\,\dd u$. By the Markov property, $L'$ is independent of $\mathcal F_T$ under $P_0$ and has the law of $L_\infty$, so $\E L'=1$. Using $|\min(1,a)-\min(1,b)|\le\min(1,|a-b|)$, $e^{-\Gamma T}|1-L'|\le1+L'$, subadditivity of $\min(1,\cdot)$, and Jensen's inequality for the concave function $\min(1,\cdot)$ conditional on $\mathcal F_T$,
\begin{align*}
\E_0\min(1,|L_T-L_\infty|)&\le\E_0\min(1,M_T)\\
&\quad+\E_0\min(1,M_TL')\\
&\le2\,\E_0\min(1,M_T).
\end{align*}
Finally, $\E_0\min(1,M_T)=P_0(M_T>1)+\tilde P(M_T\le1)$ with $\dd\tilde P=M_T\dd P_0$. Since $\ln M_T$ is normal with mean $\mp JT$ and variance $2JT$ under $P_0$ and $\tilde P$, each term equals $Q_{\mathcal N}(\sqrt{JT/2})$, so $\E_0\min(1,M_T)=2Q_{\mathcal N}(\sqrt{JT/2})$. Hence $P_e^\star(T)-P_e^\star(\infty)\le\tfrac12\E_0\min(1,|L_T-L_\infty|)\le2Q_{\mathcal N}(\sqrt{JT/2})$.
\end{proof}

\begin{corollary}[Sufficient information criterion]
\label{cor:criterion}
Let $\Lambda>1$. If $JT\ge4\ln\Lambda$, then
\begin{equation}
0\le P_e^\star(T)-P_e^\star(\infty)\le\frac{2}{\Lambda\sqrt{4\pi\ln\Lambda}} .
\label{eq:criterion}
\end{equation}
\end{corollary}

This follows from $Q_{\mathcal N}(z)\le e^{-z^2/2}/(z\sqrt{2\pi})$ for $z>0$; the restriction $\Lambda>1$ ensures $\ln\Lambda>0$. Since $P_e^\star(\infty)\simeq\ell/(2\Lambda)$, this gives $P_e^\star(T)/P_e^\star(\infty)-1=O((\ln\Lambda)^{-3/2})$ uniformly in windows with $JT\ge4\ln\Lambda$.

For a fixed acquisition window, $JT\ge4\ln\Lambda$ is sufficient, but not necessary, for the excess error to be at most the right-hand side of Eq.~\eqref{eq:criterion}; data-dependent stopping is a separate problem~\cite{DAnjou2016,Gasbarri2024}. The criterion depends on the information $JT$ accumulated during the window, not on the ratio $T/T_1$. For $J=218\,\mu\mathrm{s}^{-1}$ and $T_1=86\,\mu\mathrm{s}$, a window of $0.2\,\mu$s ($T/T_1\approx2\times10^{-3}$) already brings the rigorous bound on $P_e^\star(T)-P_e^\star(\infty)$ down to $1.1\%$ of $P_e^\star(\infty)$. Requiring the rigorous bound to be below $1\%$ of $P_e^\star(\infty)$ gives $JT\ge37$, $44$, and $50$ for $\Lambda=2.4\times10^3$, $1.9\times10^4$, and $10^5$, respectively.

The bound is loose in the crossover region, $2\ln\Lambda\lesssim JT\lesssim4\ln\Lambda$, where the upper bound on the total error exceeds the simulated total error by up to a factor of $1.8$ in our data, and by up to $2.4$ for shorter windows. As a bound on the excess above the floor it is looser, by a median factor of $3$ in this region. A heuristic interpolation in this region is
\begin{equation}
P_e^\star(T)\approx P_e^\star(\infty)+Q_{\mathcal N}\!\left(\sqrt{JT/2}\right),
\label{eq:heuristic}
\end{equation}
the sum of the relaxation floor and the error of the decay-free Gaussian test.

\begin{figure*}[t]
\includegraphics[width=\textwidth]{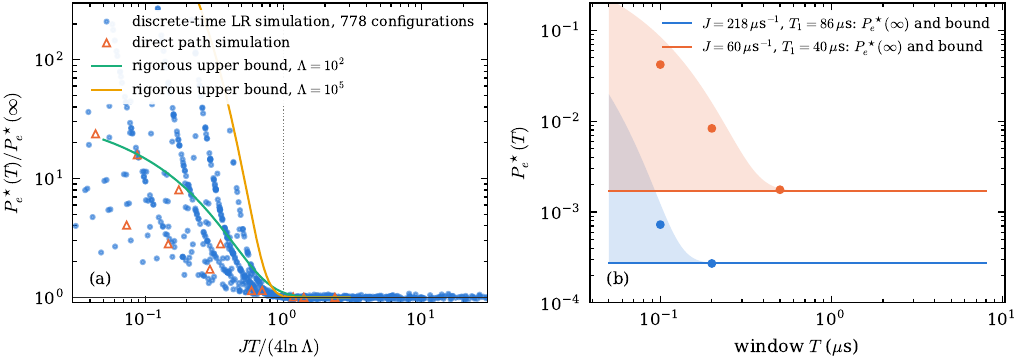}
\caption{Finite windows. (a) Ratio $P_e^\star(T)/P_e^\star(\infty)$ from the independent discrete-time likelihood-ratio simulations (dots, 778 configurations with $8\le\Lambda\le3.8\times10^5$) and from direct path simulation (triangles), versus $JT/(4\ln\Lambda)$. Solid lines: rigorous upper bound~\eqref{eq:sandwich} for two representative values of $\Lambda$ (the bound depends on $\Lambda$). (b) Examples for $J=218\,\mu\mathrm{s}^{-1}$, $T_1=86\,\mu\mathrm{s}$ ($\Lambda=1.87\times10^4$) and $J=60\,\mu\mathrm{s}^{-1}$, $T_1=40\,\mu\mathrm{s}$ ($\Lambda=2400$). Lines: $P_e^\star(\infty)$. Shaded: region allowed by Theorem~\ref{thm:finite}. Points: numerical optimum ($\pm2$ standard errors), shown where the allowed region is wider than $0.1\%$.}
\label{fig:finite}
\end{figure*}

\section{Numerical validation}
\label{sec:numerics}

We compare independent simulations with the exact results and finite-window bounds and assess the accuracy of Eq.~\eqref{eq:heuristic}. Appendix~\ref{app:numerics} gives the numerical details, and Table~\ref{tab:validation} summarizes the checks.

\emph{Discrete-time likelihood ratio.} Our first implementation divides the record into steps of fixed information content and restricts the decay time to this grid. The likelihood ratio is then an explicit mixture over decay steps, the discrete analog of Eq.~\eqref{eq:LT}, and rare events are sampled by importance sampling over the decay step and the noise, with exact path weights. For the discretized model the likelihood ratio is computed exactly, with no filter approximation. It is still not the continuous-time ratio~\eqref{eq:LT}; the two differ by a discretization error that vanishes with the step size. We measured this error where the finite-window gap is negligible ($\Lambda=30$ and $300$; information per step $2\varepsilon$ with $\varepsilon=0.005$--$0.04$; $8\times10^5$ samples each). Averaged over the step sizes tested, the discrete-time simulation deviates from Eq.~\eqref{eq:main} by $(-0.33\pm0.11)\%$. The simulation places each decay at the end of the step in which it occurs, which delays the decay by about half a step on average. Placing the decay at the nearest step boundary instead removes the deviation at $\varepsilon=0.04$: pooled over both values of $\Lambda$, it becomes $(+0.01\pm0.22)\%$ instead of $(-0.80\pm0.22)\%$. The observed bias is therefore consistent with discretization, as the decay-placement comparison shows, while its scaling with step size is not resolved by our data (Appendix~\ref{app:numerics}).

The finite-window comparison covers 778 configurations with windows $0.1$--$8\,\mu$s and $T_1=1$--$1000\,\mu$s: 699 on a main grid with $T_1=5$--$500\,\mu$s and 79 extensions at $T_1=1$, $2$, and $1000\,\mu$s ($8\le\Lambda\le3.8\times10^5$ overall). All but one configuration lie inside the sandwich~\eqref{eq:sandwich} within three standard errors. The exception lies $3.25$ standard errors below the lower bound; among 778 independent estimates, at least one such deviation occurs with probability $0.36$ if the estimates are independent and normally distributed. In the 293 configurations where the sandwich is narrower than $1\%$, the standardized residuals $(P_{\mathrm{sim}}-P_e^\star(\infty))/\sigma_{\mathrm{sim}}$ have mean $-0.12\pm0.06$ and standard deviation $1.09$, and the weighted mean relative deviation, $(-0.34\pm0.14)\%$, agrees with the discretization bias found above. The Neyman--Pearson miss rates at $\Pfa=10^{-2}$ and $10^{-3}$ agree with Eq.~\eqref{eq:roc}, with median ratios $0.995$ and $0.998$ and 10--90\% ranges within $\pm5\%$. Over all 778 configurations, the ratio of simulation to heuristic~\eqref{eq:heuristic} lies between $0.66$ and $1.08$ (median $0.97$).

\emph{Direct path simulation.} The second implementation simulates Wiener paths under $H_0$ and integrates $L_\infty$ numerically, without using Eq.~\eqref{eq:dufresne}. With $2\times10^5$ paths for each $\Lambda=3$--$10^3$, it reproduces the gamma law~\eqref{eq:law} (Kolmogorov--Smirnov $p$ values from $0.08$ to $0.31$) and matches $P_e^\star(\infty)$ within $0.73$ standard errors. Halving the step three times changes nothing beyond the statistical resolution of $0.6\%$. We truncate the integral at scaled time $v=160$. By the argument used in the proof of Theorem~\ref{thm:finite}, this changes $P_e^\star$ by at most $\tfrac12\E\min(1,e^{W_{160}-160\mu})<1.3\times10^{-10}$ for $\Lambda\le10^3$, with $\mu=\tfrac12+1/(2\Lambda)$. At $\Lambda=10^3$ the cutoff does remove most of $\E_0L_\infty$, since that mean is carried by rare paths, but the bounded Bayes functional is insensitive to them. All twelve finite-window points we tested ($\Lambda=30,300$; $JT=1$--$32$) lie inside the sandwich.

\emph{Each hypothesis separately.} To test the change of measure and the absolute-continuity statement directly, we also simulated false alarms under $H_0$ and misses under $H_1$, with sampled decay times. At $\Lambda=30$ with $4\times10^5$ paths per hypothesis, we obtain $\Pfa=0.02874\pm0.00026$ and $\Pmiss=0.09152\pm0.00046$, compared with $P(1+x,x)=0.02884$ and $Q(x,x)=0.09163$.

\emph{Algebra.} The closed form~\eqref{eq:main} agrees with direct quadrature of the gamma integral to working precision for $\Lambda=2$--$10^6$: at least 36 significant digits in 40-digit arithmetic, improving to at least 56 in 60-digit arithmetic. The second-order coefficient in Eq.~\eqref{eq:expansion} was confirmed symbolically.

\begin{table}[t]
\caption{Summary of independent checks (Appendix~\ref{app:numerics}).}
\label{tab:validation}
\begin{ruledtabular}
\begin{tabular}{lll}
Statement & Check & Result\\
\hline
Eq.~\eqref{eq:law} & zero-flux ODE (App.~\ref{app:second}) & exact\\
Eq.~\eqref{eq:law} & path simulation, KS test & $p=0.08$--$0.31$\\
Eq.~\eqref{eq:main} & quadrature & $\ge36$ digits\\
Eq.~\eqref{eq:components} & per-hypothesis simulation & $<0.4\sigma$\\
Eq.~\eqref{eq:roc} & Neyman--Pearson rates & medians $0.995$, $0.998$\\
Eq.~\eqref{eq:expansion} & symbolic series & exact\\
Eq.~\eqref{eq:main} & simulation, $\varepsilon=0.005$--$0.04$ & $(-0.33\pm0.11)\%$\\
Eq.~\eqref{eq:main} & simulation, decay moved & $(+0.01\pm0.22)\%$\\
Eq.~\eqref{eq:sandwich} & 778 + 12 configurations & consistent\\
Eq.~\eqref{eq:heuristic} & 778 configurations & ratio $0.66$--$1.08$\\
\end{tabular}
\end{ruledtabular}
\end{table}


\section{Finite-response benchmark}
\label{sec:cavity}

We take the low-power resonator parameters $\kappa/(2\pi)=1.4$ MHz and $f_g=7.852400$, $f_e=7.852295$ GHz from Bultink \emph{et al.}~\cite{Bultink2018}, Fig.~2(a). Here $\kappa$ is the energy decay rate and angular-frequency linewidth: $\kappa=2\pi(1.4)\,\mu\mathrm{s}^{-1}$, with cavity amplitude decay rate $\kappa/2$. The assumed midpoint step drive gives detunings $\pm 2\pi(0.0525)\,\mu\mathrm{s}^{-1}$. For this representative comparison we assume $T_1=40\,\mu$s and $J=8\,\mu\mathrm{s}^{-1}$ ($\Lambda=320$). Bultink \emph{et al.} report a measured $T_1=15\,\mu$s for their device.

In both models, preparation and the start of drive and acquisition define the same $t=0$. The cavity starts empty and the instantaneous pointer responds immediately. Both models use the same unit-white-noise normalization and $J=(\mu_e^{\rm ss}-\mu_g^{\rm ss})^2/2$. In the cavity model this is a steady-state rate, with a time-dependent mean separation during ring-up. The modeled detection chain is a fixed homodyne quadrature along the steady-state pointer separation with ideal white Gaussian noise. Coupling, gain, and noise scale enter only through the assumed $J$. The resonator pull $f_g-f_e=105$ kHz is much smaller than the linewidth, whereas many devices use a pull comparable to $\kappa/(2\pi)$. At fixed drive power, $J$ itself depends on the linewidth and the pull. The comparison therefore isolates the effect of response time at a given information rate and is not an optimization of the resonator. The model includes linear ring-up and cavity memory after the qubit jump. It omits finite amplifier or digitizer response, colored noise, amplifier saturation, and pulse shaping or active depletion. The qubit follows the decay-only dynamics of (A2).

The complex amplitude satisfies $\dot\alpha=-a_q\alpha+\epsilon$, with $a_q=\kappa/2+i(\omega_q-\omega_d)$, where $\omega_g$ and $\omega_e$ are the resonator frequencies with the qubit in $g$ and in $e$, and $\omega_d$ is the drive frequency. A trajectory that jumps at $s$ follows the excited amplitude until $s$. Its subsequent difference from the ground reference is $[\alpha_e(s)-\alpha_g(s)]\exp[-a_g(t-s)]$, since both trajectories then obey the ground-state equation. We project the difference onto the steady-state separation axis and scale the record so that a surviving trajectory has steady-state drift $\sqrt{2J}$. For whitened bin increments $z$ and corresponding conditional mean vector $m_s$, the conditional ratio is $M_s(z)=\exp(z\cdot m_s-\|m_s\|^2/2)$. Marginalizing over the jump time gives
\begin{equation}
L(z)=e^{-T/T_1}M_T(z)+\int_0^T M_s(z)e^{-s/T_1}\frac{\dd s}{T_1},
\end{equation}
where $M_T$ represents trajectories that survive throughout the window. The same equal-prior Bayes rule is used in both models: decide excited when $L(z)>1$. This is optimal for the observed bins with the exact decay-time mixture, approximated numerically by quadrature. The instantaneous comparison uses a drift of $\sqrt{2J}$ until decay and zero afterwards.

We integrate the drift exactly within each bin and approximate the decay integral with midpoint templates and exact exponential cell weights. We draw records from the equal-prior mixture with continuous exponential decay times and average the posterior loss $1/[1+\exp(|\ln L|)]$. With the exact binned likelihood this average equals the Bayes error of the binned record, which cannot be smaller than the continuous-record Bayes error. The midpoint quadrature makes it an estimate of the binned-record error; the decay-cell refinement below assesses that effect. The plotted windows use $30{,}000$ records with bins at most $20$ ns and decay-time cells at most $25$ ns. Threshold scans use respective spacings of at most $10$ and $12.5$ ns with $100{,}000$ records per window. Near the crossing, halving the bin width from $10$ to $5$ ns changes $P_e$ by $2.4\times10^{-4}$ for instantaneous response ($T=0.70\,\mu$s) and $9.4\times10^{-5}$ at $1.4$ MHz ($T=1.35\,\mu$s), both below one Monte Carlo standard error. Refining decay cells from $50$ to $6.25$ ns shifts either estimate by less than $2\times10^{-6}$. Increasing the sample count from $7{,}500$ to $120{,}000$ reduces the standard errors by approximately fourfold.

For Fig.~\ref{fig:finite}(b) at $J=60\,\mu\mathrm{s}^{-1}$, $T_1=40\,\mu$s, and $T=0.10\,\mu$s, Eq.~\eqref{eq:main} gives a floor of $0.00170674$. We obtain $P_e=0.04233\pm0.00024$ under instantaneous response, consistent with the discrete-time likelihood-ratio estimate $0.04200\pm0.00021$ in Fig.~\ref{fig:finite}(b). A cavity with $\kappa/(2\pi)=10^5$ MHz, used as a numerical limit, gives $0.04234\pm0.00024$ using the same random stream. These uncertainties are one standard error.

\begin{figure}[t]
\includegraphics[width=\columnwidth]{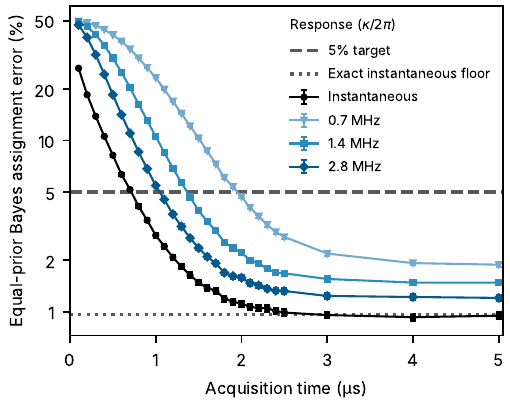}
\caption{Representative dispersive-readout simulation. Equal-prior Bayes assignment error at matched $J=8\,\mu\mathrm{s}^{-1}$ and $T_1=40\,\mu$s. Error bars show $1.96$ Monte Carlo standard errors. The dotted line gives the exact instantaneous-response floor. Linewidth labels are $\kappa/(2\pi)$.}
\label{fig:cavity}
\end{figure}

On a $20$ ns acquisition grid, the first windows with $\widehat P_e+2\,\mathrm{SE}<5\%$ were $0.72\,\mu$s (instantaneous) and $1.38\,\mu$s ($1.4$ MHz). The corresponding times in the linewidth sweep were $1.96\,\mu$s at $0.7$ MHz and $1.06\,\mu$s at $2.8$ MHz. A local $5$ ns scan ($300{,}000$ records per window, the same bin and quadrature spacings) gives the results in Table~\ref{tab:cavitycross}. The first qualifying windows shift to $0.715$ and $1.370\,\mu$s. Figure~\ref{fig:cavity} shows the broader simulated acquisition-time dependence. For the representative cavity, the first qualifying window is $0.655\,\mu$s later than in the instantaneous model.

\begin{table}[t]
\caption{Local 5 ns scan. The adjacent windows shown here straddle the criterion $\widehat P_e+2\,\mathrm{SE}<5\%$. Uncertainties are one Monte Carlo standard error.}
\label{tab:cavitycross}
\begin{ruledtabular}
\begin{tabular}{lcc}
Response & $T$ ($\mu$s) & $\widehat P_e$ (\%) \\
\hline
Instantaneous & 0.710 & $4.9750\pm0.0181$ \\
Instantaneous & 0.715 & $4.9364\pm0.0180$ \\
$1.4$ MHz & 1.365 & $4.9694\pm0.0174$ \\
$1.4$ MHz & 1.370 & $4.9243\pm0.0173$ \\
\end{tabular}
\end{ruledtabular}
\end{table}

We also tested the fast-cavity limit at the benchmark's $J=8\,\mu\mathrm{s}^{-1}$ and $T_1=40\,\mu$s. At $T=0.70$ and $0.72\,\mu$s the instantaneous model gives $P_e=0.0509103$ and $0.0490654$. With $\kappa/(2\pi)=10^5$ MHz the same random draws give $0.0509118$ and $0.0490667$. Each estimate has a Monte Carlo standard error of about $2.6\times10^{-4}$, whereas each matched difference is about $1.4\times10^{-6}$.

\subsection{Late-time error and the instantaneous-response approximation}
\label{sec:cavityfloor}

There are two distinct effects of finite response. For a trajectory that remains excited, let $r(t)$ be the projected separation in units of its steady-state value. At midpoint drive, writing $a=\kappa/2$ and $\delta=(\omega_g-\omega_e)/2$, the amplitude equation gives
\begin{equation}
r(t)=1-e^{-at}\left[\cos(\delta t)+\frac{a}{\delta}\sin(\delta t)\right].
\label{eq:cavityrise}
\end{equation}
The conditional information accumulated by time $T$ is $I(T)=J\int_0^T r(t)^2\dd t$. At late times, $I(T)=J(T-t_{\rm d})+o(1)$, where $t_{\rm d}=\int_0^\infty[1-r(t)^2]\dd t$. In the limit $|\delta|/a\to0$, $r(t)$ tends to $1-(1+at)e^{-at}$ and $t_{\rm d}$ tends to $11/(2\kappa)$ at fixed $\kappa$. For the $1.4$ MHz cavity, Eq.~\eqref{eq:cavityrise} gives $t_{\rm d}=0.621\,\mu$s, comparable to the $0.655\,\mu$s shift between the first qualifying $5\%$ windows. A qubit that decays during ring-up produces a weaker separation at the jump. Its post-jump transient starts from $r(s)$ and then decays, so even a long acquisition cannot recover the information lost on those trajectories. The delay $t_{\rm d}$ describes the surviving trajectory. The error floor requires the full decay-time mixture.

To distinguish a shift in the floor from incomplete convergence, let $P_{e,\rm cav}^\star(T)$ denote the continuous-record Bayes error for this model. Split the excited likelihood into contributions from decays before and after $U$, where $0<U<T$. At midpoint drive $a_e=a_g^*$, so $\alpha_e(t)=\alpha_g(t)^*$ for a real drive amplitude. The separation $\alpha_e-\alpha_g$ and its steady-state value are then both imaginary, so the separation at the jump is $r(s)$ times the steady-state separation, and the transient that follows has magnitude $|r(s)|e^{-a(t-s)}$ in the same units. For the early contribution the conditional drift after $T$ therefore has $L^2$ norm at most $\sqrt{2J/\kappa}\,|r(s)|e^{-a(T-s)}$. Its contribution to the risk reduction from extending the window is bounded by the total variation of the remaining Gaussian shift, averaged over early decays. For the late contribution, the risk at $T$ is bounded above by the overlap computed from the prefix ending at $U$, where all the late trajectories have the same mean. This gives
\begin{align}
0 &\le P_{e,\rm cav}^\star(T)-P_{e,\rm cav}^\star(\infty)
\le B(T,U),\notag\\
B(T,U)&=\frac{\sqrt{2J/\kappa}}{4}
\int_0^U |r(s)| e^{-a(T-s)}\Gamma e^{-\Gamma s}\dd s\notag\\
&\quad+\frac12\E_0\min(1,wM_U),
\label{eq:cavtail}
\end{align}
where $w=e^{-\Gamma U}$ and $M_U$ is the likelihood ratio for a trajectory held excited through $U$. The last expectation is
\begin{equation}
Q_{\mathcal N}\!\left(\frac{D}{2}-\frac{\ln w}{D}\right)
+wQ_{\mathcal N}\!\left(\frac{D}{2}+\frac{\ln w}{D}\right),
\quad D=\sqrt{2I(U)}.
\label{eq:cavoverlap}
\end{equation}

To obtain Eq.~\eqref{eq:cavtail}, denote the unnormalized early and late likelihood contributions by $A$ and $C$. The inequality $\min(1,A_T+C_T)\le\min(1,A_T)+\min(1,C_T)$ bounds the finite-window overlap, while $\min(1,A_\infty+C_\infty)\ge\min(1,A_\infty)$ bounds the infinite-window overlap from below. Since $\min(1,a)-\min(1,b)\le(a-b)^+$, the early overlap difference is at most $\E_0(A_T-A_\infty)^+\le\int_0^U\Gamma e^{-\Gamma s}\,\E_0[M^{(T)}_s(1-R_s)^+]\,\dd s$. Here $M^{(T)}_s$ is the conditional likelihood ratio of the record up to $T$ for a decay at $s$, and $R_s$ is the likelihood ratio of the Gaussian shift that remains after $T$. Under $P_0$, $R_s$ is independent of $\mathcal F_T$ and $\E_0M^{(T)}_s=1$, so the integrand is $\E_0(1-R_s)^+$, the total variation between the two remaining Gaussian laws. For a shift of norm $d$, that variation is $2\Phi(d/2)-1\le d/2$, with $\Phi$ the standard normal cumulative distribution function. For the late contribution, conditional Jensen gives $\E_0\min(1,C_T)\le\E_0\min(1,wM_U)$ since $\E_0[C_T\mid\mathcal F_U]=wM_U$. The factor $1/2$ in the Bayes risk gives the coefficients in Eq.~\eqref{eq:cavtail}. Equation~\eqref{eq:cavoverlap} follows from the normal law of $\ln M_U$, with variance $D^2$ and means $\mp D^2/2$ under the ground and held-excited laws.

At the representative operating point, the $5\,\mu$s estimate in Fig.~\ref{fig:cavity} is $1.479\pm0.024\%$ (one Monte Carlo standard error). Minimizing Eq.~\eqref{eq:cavtail} over $T/2<U<T$ bounds the remaining continuous-record error reduction by $0.012$ percentage points at that window, compared with a $0.521$ percentage-point excess of the estimate above the instantaneous floor. The truncation bound concerns the continuous-record model. The simulation also has finite bin and decay-quadrature resolution.

\begin{figure}[t]
\includegraphics[width=\columnwidth]{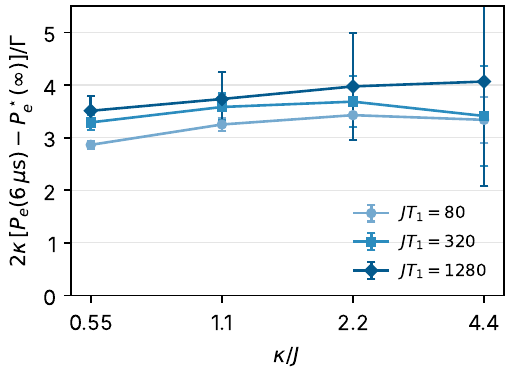}
\caption{Scaled late-time excess of the cavity model over the exact instantaneous floor, $2\kappa[\widehat P_e(6\,\mu\mathrm{s})-P_e^\star(\infty)]/\Gamma$, at fixed $J=8\,\mu\mathrm{s}^{-1}$ and fixed resonator pull. The values $\kappa/J=0.55$, $1.1$, $2.2$, and $4.4$ correspond to $\kappa/(2\pi)=0.7$, $1.4$, $2.8$, and $5.6$ MHz. Error bars show two Monte Carlo standard errors. Table~\ref{tab:cavityfloor} lists the same points as ratios to the floor.}
\label{fig:scaling}
\end{figure}

The sweep in Fig.~\ref{fig:scaling} varies $T_1$ from $10$ to $160\,\mu$s ($\Lambda=80$, $320$, $1280$) and $\kappa/(2\pi)$ from $0.7$ to $5.6$ MHz at fixed $J$ and fixed resonator pull. Each point uses $50{,}000$ records (seed $18731$), bin widths of at most $25$ ns, and decay cells of at most $35$ ns. Appendix~\ref{app:sweep} lists the estimates as ratios to the instantaneous floor. The largest continuous-record truncation bound at $6\,\mu$s on this grid is $0.051$ percentage points. Halving the bin and decay-cell widths at $(\kappa/(2\pi),\Lambda)=(0.7\,\mathrm{MHz},320)$, $(1.4\,\mathrm{MHz},320)$ and $(5.6\,\mathrm{MHz},1280)$ shifts the estimates by at most $0.057$ percentage points, or at most $2.15$ combined Monte Carlo standard errors. At the representative point, bins and decay cells of a quarter of the original width with $2\times10^5$ records give $1.461\pm0.009\%$, consistent with $1.468\pm0.018\%$ on the original grid. The same estimator with instantaneous response gives $0.956\pm0.008\%$ at $6\,\mu$s, compared with the exact floor of $0.9585\%$.

On this grid the scaled excess $2\kappa[\widehat P_e(6\,\mu\mathrm{s})-P_e^\star(\infty)]/\Gamma$ lies between $2.9$ and $4.1$. It changes little with $\kappa/J$ and rises slowly with $\Lambda$. In the language of Eq.~\eqref{eq:Teff}, the cavity lengthens the effective decision time by about $3/\kappa$ to $4/\kappa$. This is shorter than the delay $t_{\rm d}$ of the surviving trajectory, for which $\kappa t_{\rm d}$ approaches $11/2$. One possible reason is that the ring-down after a jump still carries information about the initial state; we have not tested this. We regard the scaling as an empirical trend over the tested grid. The truncation bound limits what a longer continuous record could remove, and the refinement checks indicate that the excess persists as the discretization is refined. Neither result proves that the continuous-record floor is higher.

At $T=4\ln\Lambda/J$, repeating the sweep with an independent random stream (seed $19019$) gives point estimates above the instantaneous upper bound~\eqref{eq:sandwich} in all twelve cases. The smallest margin is $2.3$ standard errors, at $(5.6\,\mathrm{MHz},1280)$. For $\Lambda=320$ the estimates range from $2.213\pm0.024\%$ at $0.7$ MHz to $1.099\pm0.017\%$ at $5.6$ MHz, compared with the instantaneous upper bound of $1.027\%$. These comparisons apply to the fixed-pull grid studied here.

\section{Historical validation and prior work}
\label{sec:comparison}

\emph{Gambetta et al.~\cite{Gambetta2007}.} Their model, Eq.~(2.2) of Ref.~\cite{Gambetta2007}, coincides with (A1)--(A4) under the mapping~\eqref{eq:gambetta_map}, with equal priors for the nonlinear filter and visibility $F=1-\Pmiss-\Pfa=1-2P_e$, which they call fidelity. We checked in three ways that the conventions agree. Our semi-analytic optimally timed boxcar filter reproduces their boxcar column, including the optimal integration times (Table~\ref{tab:gambetta}). Their fixed-lifetime column is reproduced by $\mathrm{erf}(\sqrt{\mathrm{SNR}/2})$. Finally, they quote a nonlinear-filter operating point at $\mathrm{SNR}=10$ with fidelities $0.92$ for the ground state, $0.76$ for the excited state, and $0.84$ on average, and Theorem~\ref{thm:main} gives $1-2\Pfa=0.918$, $1-2\Pmiss=0.764$, and $F^\star=0.841$.

In the nonlinear-filter column, the exact optimum implies larger SNRs than the Monte Carlo estimates at two target visibilities: $19.5$ instead of $18$ for $F=90\%$, and $346.5$ instead of $269$ for $F=99\%$ ($P_e=0.005$, Table~\ref{tab:gambetta}). Their nonlinear-filter visibilities were computed with $10^4$ simulated records per initial state. At the quoted SNRs the exact optimal visibilities are $0.8941$ and $0.9876$, which lie $1.9$ and $2.2$ standard deviations of such an estimate below the targets. Near $99\%$, $F^\star$ has a shallow local slope against log SNR ($\dd F^\star/\dd\ln\mathrm{SNR}=0.0105$ at $\mathrm{SNR}=269$), so a visibility fluctuation of $0.002$ shifts the inferred SNR by $20$--$25\%$. The differences are therefore consistent with the statistical resolution of the original Monte Carlo estimates. Reference~\cite{Gambetta2007} does not say how the tabulated SNRs were extracted, so we cannot trace the differences further. The remaining rows agree within the stated precision.

\begin{table*}[t]
\caption{Comparison with Table~I of Ref.~\cite{Gambetta2007}. Columns 2--3: their boxcar SNR and optimal time $\tau_{\mathrm{opt}}$, with our recomputation in parentheses. Column 4: their nonlinear-filter SNR. Column 5: exact optimal fidelity at that SNR, Eq.~\eqref{eq:main}. Column 6: exact SNR at which $F^\star$ equals the target. Column 7: deviation in units of the standard deviation of a $10^4$-trajectory estimate.}
\label{tab:gambetta}
\begin{ruledtabular}
\begin{tabular}{ccccccc}
$F$ & $\mathrm{SNR}_{\mathrm{BC}}$ (our $F$) & $\tau_{\mathrm{opt}}$ (ours) & $\mathrm{SNR}_{\mathrm{NL}}$ & $F^\star(\mathrm{SNR}_{\mathrm{NL}})$ & $\mathrm{SNR}^\star(F)$ & $\Delta/\sigma$\\
\hline
0.50 & 1.47 (0.5005) & 0.82 (0.817) & 1.1 & 0.50084 & 1.09 & --\\
0.67 & 4.05 (0.6700) & 0.55 (0.552) & 2.9 & 0.67127 & 2.88 & --\\
0.90 & 29.9 (0.9000) & 0.17 (0.171) & 18 & 0.89412 & 19.49 & 1.9\\
0.95 & 77.3 (0.9500) & 0.087 (0.087) & 48 & 0.94929 & 48.87 & 0.3\\
0.99 & 574 (0.9900) & 0.018 (0.018) & 269 & 0.98760 & 346.5 & 2.2\\
\end{tabular}
\end{ruledtabular}
\end{table*}

Over $20\lesssim\mathrm{SNR}\le3000$, the optimally timed boxcar has an error $1.35$--$1.60$ times the optimum (Fig.~\ref{fig:fidelity}). This is consistent with its asymptote $1-F_{\mathrm{BC}}\simeq\ln[(1+\mathrm{SNR})/\sqrt\pi]/\mathrm{SNR}$ [Eq.~(3.10) of Ref.~\cite{Gambetta2007}] compared with $1-F^\star\simeq[\ln(2\,\mathrm{SNR})+1-\gamma]/(2\,\mathrm{SNR})$; the ratio approaches $2$ only logarithmically.

\emph{Ng and Tsang~\cite{NgTsang2014}.} Our model is the decay-only case of their framework. Their closed form for deterministic signals, $Q_{\mathcal N}(\sqrt{JT/2})$ in the present notation, is exactly the Gaussian term in Theorem~\ref{thm:finite}, and for this case Theorem~\ref{thm:main} and Corollaries~\ref{cor:roc}--\ref{cor:criterion} give the evaluation with transitions that they identified as open, exactly for $T\to\infty$ and through the rigorous bounds of Theorem~\ref{thm:finite} at finite $T$.

\emph{Change-point and filtering theory.} Equation~\eqref{eq:LT} has the structure of a Shiryaev--Roberts-type statistic with exponential discounting. As $\Gamma\to0$ at fixed $J$, $L_\infty\to0$ in probability, as it must for a qubit that no longer decays. The nondegenerate object is the rescaled ratio $L_\infty/\Gamma=\int_0^\infty e^{-\Gamma s}M_s\,\dd s\overset{d}{=}1/(JZ)$, which by Eq.~\eqref{eq:law} converges in law to $\int_0^\infty M_s\,\dd s\overset{d}{=}1/(JZ_1)$ with $Z_1\sim\mathrm{Exp}(1)$. This is the inverse-gamma (Fr\'echet) stationary law of the Shiryaev--Roberts diffusion~\cite{Shiryaev1963,PollakSiegmund1985,FeinbergShiryaev2006} in the present time normalization. The same likelihood ratio appears in the Wiener disorder problem with a prior atom at zero~\cite{GapeevPeskir2006}. There, as in other Bayesian quickest-detection and sequential-testing problems~\cite{Shiryaev1963,Johnson2022,PeskirShiryaev2006,PoorHadjiliadis2008} and their quantum counterparts~\cite{Fanizza2023,Gasbarri2024,RodaSalichs2025}, the question is when to stop; here it is a terminal test of the initial state. The leading-order scaling of the optimal error is of the type established in Refs.~\cite{KhasminskiiZeitouni1996,Golubev2000} for filtering of rarely switching chains.

\section{Discussion}
\label{sec:discussion}

The exact relaxation floor determines the feasible error targets in the instantaneous model. For a target $p$ strictly above the floor and below $1/2$, Theorem~\ref{thm:finite} gives the sufficient time
\begin{equation}
T\ge \frac{2}{J}\left[Q_{\mathcal N}^{-1}\!\left(\frac{p-P_e^\star(\infty)}{2}\right)\right]^2 .
\end{equation}
At $J=8\,\mu\mathrm{s}^{-1}$ and $T_1=40\,\mu$s, the floor is $0.9585\%$ and the bound guarantees $5\%$ error by $1.051\,\mu$s, rounded up. On the refined 5 ns grid the first windows with $\widehat P_e+2\,\mathrm{SE}<5\%$ are $0.715\,\mu$s for instantaneous response and $1.370\,\mu$s for the representative cavity at matched steady-state information rate and lifetime. The comparison shows how cavity dynamics can change an acquisition-time decision even when the steady-state information rate is known. When many shots are combined to certify a state and each shot carries a fixed overhead, the window that minimizes the total certification time is set by the multi-shot error exponent rather than by single-shot fidelity~\cite{bugu2026beyond,bugu2026anonymous}.

Table~\ref{tab:design} gives the information requirements for selected error targets. The ROC~\eqref{eq:roc} and prior-dependent risk~\eqref{eq:priors} give optimal thresholds for asymmetric costs and priors. These quantities benchmark any filter on records obeying (A1)--(A4).

\begin{table}[t]
\caption{Information per relaxation time required for a target optimal assignment error (equal priors, $T\to\infty$), from Eq.~\eqref{eq:main}; values in parentheses solve the leading-order law $(\ln\Lambda+1-\gamma)/\Lambda=1-F^\star$.}
\label{tab:design}
\begin{ruledtabular}
\begin{tabular}{ccc}
$P_e^\star$ & $\Lambda=JT_1$ & $\mathrm{SNR}_{T_1}=\Lambda/2$\\
\hline
$5\times10^{-3}$ & 693.0 (697.0) & 346.5\\
$5\times10^{-4}$ & $9.586\times10^3$ ($9.591\times10^3$) & $4.793\times10^3$\\
$5\times10^{-5}$ & $1.2128\times10^5$ ($1.2129\times10^5$) & $6.064\times10^4$\\
$5\times10^{-6}$ & $1.4618\times10^6$ ($1.4618\times10^6$) & $7.309\times10^5$\\
\end{tabular}
\end{ruledtabular}
\end{table}

The finite-window theorem is specific to the instantaneous-response model. The cavity comparison isolates linear pointer dynamics with a midpoint step drive, fixed homodyne axis, white Gaussian noise, and one irreversible jump. Colored noise, thermal excitation, leakage, measurement-induced transitions, and shaped drive or depletion pulses can change the record likelihood and the acquisition-time decision~\cite{Chen2023,Khezri2023,Dumas2024,Hazra2025}. The bandwidth sweep fixes $J$ by rescaling the gain. In the simulations, the long-window error at fixed steady-state $J$ also increases, by about $3$--$4$ times $\Gamma/(2\kappa)$ over the tested grid. The largest tested linewidth, $\kappa/(2\pi)=5.6$ MHz, is below the tens of megahertz used in recent fast readout~\cite{Spring2025}. The truncation bound of Sec.~\ref{sec:cavityfloor} separates this increase from the residual error due to a finite record.

The optimal filtering rule is established in prior work~\cite{Gambetta2007,NgTsang2014}. The closed-form contribution is the evaluation of its infinite-window error, ROC, and unequal-prior risk for the instantaneous Gaussian decay-only model via the inverse-gamma likelihood-ratio law. The finite-window theorem controls the gap to that floor.

\section{Conclusion}
\label{sec:conclusion}

For the minimal model of relaxation-limited continuous qubit readout, the likelihood ratio of the full record is a Brownian perpetuity, and Dufresne's identity gives its law. From this, the optimal single-shot error, the optimal ROC, and the prior-dependent risk follow in closed form in terms of a single parameter, the information per relaxation time $\Lambda=JT_1$. The strong-measurement law $(\ln\Lambda+1-\gamma)/(2\Lambda)$ holds with an explicitly bounded remainder. Finite windows are controlled by a rigorous sandwich, which shows for $\Lambda>1$ that $JT\ge4\ln\Lambda$ is sufficient for the limit to be attained to $O(1/(\Lambda\sqrt{\ln\Lambda}))$. Within this model, exact values can therefore replace numerical estimates of the optimal filter's performance. The representative cavity benchmark quantifies how finite pointer response changes the acquisition time for a prescribed error. A truncation bound for the midpoint-drive cavity and a sweep over $\kappa/J$ and $JT_1$ give numerical evidence that the cavity response also raises the long-window error at matched steady-state information rate, by about $3$--$4$ times $\Gamma/(2\kappa)$ over the tested grid.

\appendix

\section{Derivation of Eq.~\eqref{eq:law} without Dufresne's identity}
\label{app:second}

Let $A=\int_0^\infty e^{W_v-\mu v}\dd v$ with $\mu=\tfrac12+1/(2\Lambda)$, so that $L_\infty=A/(2\Lambda)$ by Eq.~\eqref{eq:timechange}. For $h>0$, the strong Markov property gives the distributional identity
\begin{equation}
A\overset{d}{=}\int_0^h e^{W_v-\mu v}\dd v+e^{W_h-\mu h}A',
\label{eq:perp}
\end{equation}
where $A'$ is an independent copy of $A$. Equation~\eqref{eq:perp} is a perpetuity equation with contraction factor $e^{W_h-\mu h}$, $\E\ln e^{W_h-\mu h}<0$. Its solution in law is therefore unique~\cite{Vervaat1979}. Expanding Eq.~\eqref{eq:perp} to first order in $h$ for a smooth test function shows that the density $p$ of $A$ is stationary for the generator $\varphi\mapsto(1+(\tfrac12-\mu)a)\varphi'+\tfrac12a^2\varphi''$, i.e., it satisfies the zero-flux condition
\begin{equation}
\tfrac12\,(a^2p)'=\left[1+\left(\tfrac12-\mu\right)a\right]p .
\label{eq:zeroflux}
\end{equation}
Direct substitution shows that $p(a)\propto a^{-(1+2\mu)}e^{-2/a}$ solves Eq.~\eqref{eq:zeroflux}. This density is normalizable, and $2/A\sim\mathrm{Gamma}(2\mu,1)$. With $2\mu=1+1/\Lambda$ we recover $L_\infty=A/(2\Lambda)=1/(\Lambda Z)$, $Z\sim\mathrm{Gamma}(1+1/\Lambda,1)$.

\section{Proof of Proposition~\ref{prop:asym}}
\label{app:bounds}

Let $u=x\ln x-x-\ln\Gamma(1+x)$, so that $P_e^\star(\infty)=\tfrac12(1-e^u)$ by Eq.~\eqref{eq:main}. Since $\Pfa+\Pmiss=1-e^u\ge0$, we have $u\le0$ for all $x>0$.

\emph{Expansion.} The series $\ln\Gamma(1+x)=-\gamma x+\sum_{k\ge2}(-1)^k\zeta(k)x^k/k$ converges for $|x|<1$. Inserting it into $\tfrac12(1-e^u)$ and expanding in $x$, with $\ln x$ treated as an independent symbol, gives the first two coefficients of Eq.~\eqref{eq:expansion}. The next coefficient is a cubic polynomial in $\ln\Lambda$ involving $\zeta(3)$, which proves the stated remainder.

\emph{Bounds.} For $0<x\le1$ the series above alternates with terms decreasing in magnitude, so $0\le\ln\Gamma(1+x)+\gamma x\le\zeta(2)x^2/2$. With $a=x\ell$ this gives $a\le-u\le a+\pi^2x^2/12$. For $u\le0$, $-u-u^2/2\le1-e^u\le-u$. Combining these yields
\[
\frac a2-\frac{(a+\pi^2x^2/12)^2}{4}\le P_e^\star(\infty)\le\frac a2+\frac{\pi^2x^2}{24},
\]
which is Eq.~\eqref{eq:bounds} after substituting $a=\ell/\Lambda$ and $x=1/\Lambda$.

\section{Numerical methods}
\label{app:numerics}

The closed-form expressions were evaluated in double precision, with selected calculations repeated at 40--60 digits of precision.

\emph{Discrete-time likelihood-ratio simulation.}
Time is measured in units of $T_1$. The measurement record is discretized into steps $\delta t$, with log-likelihood increments $\pm2\varepsilon+2\sqrt{\varepsilon}\,\xi_j$, where $\xi_j$ are independent standard normal variables and $\varepsilon=\delta t/S_0$, with $S_0=1/(4\eta\Gamma_mT_1)$. The nominal value $\varepsilon=0.02$ is reduced when necessary to maintain at least 200 steps per observation window. The information per step is $2\varepsilon$.

The decay step $K$ follows a discretized exponential distribution. The likelihood ratio is evaluated as
\begin{equation*}
L=\sum_k P(K=k)\exp\left(\sum_{j<k}a_j\right),
\end{equation*}
where $a_j$ is the log-likelihood increment of step $j$. Importance sampling combines the prior distribution, a uniform early-decay proposal, and a tilted noise distribution, with exact importance weights.

The finite-window comparison comprises 778 configurations with $2\times10^4$ samples each, and the Neyman--Pearson calculations use the same sample count; the finite-window examples in Fig.~\ref{fig:finite}(b) use $10^5$ samples per configuration. A trajectory is terminated once its likelihood ratio exceeds $e^{70}$, beyond which it contributes less than $e^{-70}$ to the error estimate. It is also terminated once the expected remaining contribution after the decay falls below $e^{-40}$ of the accumulated likelihood ratio.

\emph{Discretization bias.} The data do not determine how the bias of the discrete-time simulation (Sec.~\ref{sec:numerics}) scales with step size: a bias proportional to $\varepsilon/\ell$ [$(-0.71\pm0.20)\,\varepsilon/\ell$, $\chi^2=7.1$ for 7 degrees of freedom] and a constant bias ($\chi^2=10.4$) both fit, and a linear fit with free intercept extrapolates to $(-0.06\pm0.18)\%$ at $\varepsilon\to0$, with a slope only $1.9\sigma$ from zero. The attribution of the deviation to discretization therefore rests on the decay-placement test, not on these fits.

\emph{Direct path simulation.}
Brownian trajectories were generated by Euler discretization in the rescaled time of Eq.~\eqref{eq:timechange}, and $L_\infty$ was evaluated using trapezoidal integration. The results agree with Eq.~\eqref{eq:main}, as do those of a second, independent implementation.

\emph{Analytical and numerical checks.}
The stationary-density derivation in App.~\ref{app:second}, the incomplete-gamma identity, asymptotic coefficients, ROC expressions, unequal-prior formulas, and limiting cases were checked by symbolic calculation or numerical quadrature, as appropriate.

\emph{Comparison with Ref.~\cite{Gambetta2007}.}
For the boxcar discriminator, the integrated measurement record is Gaussian conditional on the decay time. Its error probability was evaluated by integrating over the decay-time distribution, followed by optimization over the discrimination threshold and integration time.

\section{Linewidth--lifetime sweep}
\label{app:sweep}

Table~\ref{tab:cavityfloor} gives the late-time estimates behind Fig.~\ref{fig:scaling} as ratios to the exact instantaneous floor. The scripts \texttt{sweep.py} and \texttt{truncation\_bound.py}, deposited with the other benchmark code~\cite{Zenodo}, produce these estimates, the repeat at $T=4\ln\Lambda/J$, the refinement checks, and the truncation bounds.

\begin{table}[h]
\caption{Finite-response sweep at fixed $J=8\,\mu\mathrm{s}^{-1}$ and fixed resonator pull. Entries give the ratio of the estimated $6\,\mu$s cavity error to the exact instantaneous floor, with one Monte Carlo standard error.}
\label{tab:cavityfloor}
\begin{ruledtabular}
\begin{tabular}{ccccc}
$\kappa/(2\pi)$ (MHz) & $\kappa/J$ & $\Lambda=80$ & $\Lambda=320$ & $\Lambda=1280$\\
\hline
0.7 & 0.55 & $2.11\pm0.01$ & $1.98\pm0.02$ & $1.85\pm0.03$\\
1.4 & 1.10 & $1.63\pm0.01$ & $1.53\pm0.02$ & $1.45\pm0.03$\\
2.8 & 2.20 & $1.33\pm0.01$ & $1.27\pm0.02$ & $1.24\pm0.03$\\
5.6 & 4.40 & $1.16\pm0.01$ & $1.13\pm0.02$ & $1.12\pm0.03$\\
\end{tabular}
\end{ruledtabular}
\end{table}

\section*{Data availability}
The data behind every figure and table, and the scripts that produce those data, including the finite-response benchmark, the linewidth--lifetime sweep, and the truncation-bound calculation, are available at~\cite{Zenodo}.

\bibliography{references}

\end{document}